\documentclass[11pt, a4paper, onecolumn]{article}

\usepackage{bm}
\usepackage{graphicx}
\usepackage{subfigure}
\usepackage{amssymb}
\usepackage{amsmath}
\usepackage{amsfonts}
\usepackage{mathrsfs}
\usepackage{latexsym}
\usepackage[english]{babel}
\usepackage{epstopdf}
\usepackage{color}
\usepackage{array}
\usepackage{booktabs}
\usepackage{float}

\usepackage[left=1.6cm, right=1.6cm, top=1.6cm, bottom=2cm]{geometry}
\usepackage{natbib}

\newtheorem{assumption}{Assumption}
\newtheorem{theorem}{Theorem}

\allowdisplaybreaks
\providecommand{\U}[1]{\protect\rule{.1in}{.1in}}

\newtheorem{corollary}{Corollary}
\title{Nash Equilibrium Seeking without Agent Communications}
\author{%
    Luyao Wen, Zihao Ren, Guangyang Zeng, Lei Wang, and Ai-Guo Wu\thanks{The first two authors contribute equally to the work. L. Wen is with the Department of Control Science and Engineering, Tongji University, Shanghai 201804, China. Email: yao0307222@163.com. Z. Ren and L. Wang are with the College of Control Science and Engineering, Zhejiang University, Hangzhou, China (Email: zhren2000@zju.edu.cn, lei.wangzju@zju.edu.cn). G. Zeng and A.-G. Wu are with the School of Intelligent Science and Engineering, Harbin Institute of Technology, Shenzhen, China (Email: zengguangyang@hit.edu.cn, agwu@hit.edu.cn).}}

\date{}
\begin{document}

\maketitle

\begin{abstract}
This paper investigates Nash equilibrium realization when strategic decisions are continuously updated using the measured behavior of nonlinear physical agents. The strategic and mechanical dynamics constitute a bidirectional feedback interconnection: tracking discrepancies influence the game operator, while strategic adaptation drives the tracking subsystem. We construct a realization protocol using fully actuated representations and a linear polynomial assignment in the virtual input channel. The protocol requires only one decision integrator per action coordinate and does not differentiate the time-varying decision signal. A two-dimensional positive comparison system yields an explicit small-gain condition that relates the strategic update rate to the mechanical bandwidth. Under this condition, stationary Nash equilibria are exponentially realized, while the cumulative deviation from a moving equilibrium is bounded by its path length and accumulated external input corrections, without a command-filter residual. We further characterize an invariant region of nonsingular actuation and incorporate a standard barrier projection as a modular input correction. Task-space simulations on a network of three-link planar manipulators illustrate the effects of equilibrium variation and feasibility enforcement.
\end{abstract}

\section{Introduction}
Physical agents engaged in a game cannot generally implement their strategic decisions instantaneously. For a robotic team, for example, a player's preferred configuration may evolve as a function of the observed positions of its peers, whereas the actual motion is governed by mechanical dynamics. This creates a feedback problem: errors in physical realization influence the next strategic update, and strategic updates in turn generate new physical transients. Such interactions arise naturally in cooperative manipulation and formation coordination \cite{chung2009cooperative,oh2015survey,li2017distributed,zhang2023collaboration}.

Continuous-time game algorithms, including gradient play \cite{shamma2005dynamic}, extremum seeking \cite{frihauf2011nash}, operator-splitting methods \cite{de2019continuous,gadjov2020single}, and passivity-based approaches \cite{gadjov2018passivity}, provide mechanisms for finding equilibrium profiles. Distributed tracking control \cite{su2011cooperative,mei2011distributed,zhang2025h,cheng2024adaptive}, on the other hand, addresses the realization of reference signals by dynamical systems. Combining these tasks is not simply a matter of placing a tracking controller after an equilibrium solver: in the architecture considered here, the reference itself is driven by the measured physical actions. In contrast to differential games \cite{bacsar1998dynamic,engwerda2005lq,cappello2021distributed,11513992,vamvoudakis2012multi}, the desired operating point is defined by the instantaneous game, rather than a trajectory-level strategic optimization problem.

Fully actuated representations \cite{duan2021high} provide a useful means of exposing the virtual input channel of a high-order nonlinear plant. A related approach to Nash realization uses command-filtered backstepping and dynamic error compensation \citep{wen2026preprint}. Here we take a different route. Instead of reconstructing successive derivatives of a decision reference and compensating their filtering errors, we treat the velocity of the internal decision as an input to a stable mechanical servo. The feedback effect of that input is then quantified by small-gain analysis. Consequently, the controller contains no recursive command filter, virtual backstepping commands, or dynamic compensation states.

The main contributions are as follows.
\begin{itemize}
\item We propose a feedback-coupled realization law using a mixed-profile gradient and a directly assigned Hurwitz polynomial. Each agent updates its internal decision from its private objective and the measured physical actions of its peers. The mechanical servo uses this internal decision and the local physical state, without requiring derivatives of the reference.
\item We establish a two-channel small-gain criterion for the coupled dynamics. The criterion explicitly relates the game adaptation rate, mechanical bandwidth and sensitivity of peer-dependent gradients. It gives exponential convergence in stationary games and input-to-state bounds when the Nash equilibrium is moving or the virtual input is modified.
\item We derive a path-length-dependent finite-horizon bound on realization regret. Under nominal actuation, sublinear equilibrium path length implies vanishing average regret, with no constant residual originating from reference filtering. An additional integral term quantifies the effect of feasibility interventions. Nonsingular operation is addressed through an invariant sublevel and a modular barrier projection.
\end{itemize}
Section~\ref{sec:problem} introduces the problem. Section~\ref{sec:design} develops the controller and small-gain estimate, Section~\ref{sec:budget} analyzes cumulative performance, and Section~\ref{sec:safety} addresses actuation feasibility. Sections~\ref{sec.5} and~\ref{sec.6} present numerical studies and conclusions.

\paragraph{Notation.}
The Euclidean norm and its induced matrix norm are denoted by $\|\cdot\|$. Vertical concatenation is denoted by $\operatorname{col}$, $I_d$ is the identity on $\mathbb R^d$, and $\otimes$ denotes the Kronecker product. The symbols $\lambda_{\min}$ and $\lambda_{\max}$ denote the extreme eigenvalues of a symmetric matrix. Inequalities between vectors are componentwise. Write $D^+$ for the upper right Dini derivative and $[c]_+=\max\{c,0\}$.

\section{Strategic benchmark and physical implementation}\label{sec:problem}
\subsection{Instantaneous games}
Let $\mathcal V=\{1,\ldots,N\}$ index the players, with physical action $y_i\in\mathbb R^r$ and profile $y=\operatorname{col}_iy_i$. The private loss $\ell_i(y_i,y_{-i},t)$ is twice continuously differentiable in the configuration. Define
\begin{equation}
 G_i(y,t)=\nabla_{y_i}\ell_i(y,t),\qquad
 G(y,t)=\operatorname{col}_{i\in\mathcal V}G_i(y,t).
 \label{eq:game}
\end{equation}
A stationary game is included by omitting explicit time dependence.
\begin{assumption}[Game regularity]\label{ass:game}
There exist $a,b>0$ and $b_t\ge0$ such that, for every $t\ge0$ and all $y,\widehat y\in\mathbb R^{Nr}$,
\begin{align}
 \langle y-\widehat y,G(y,t)-G(\widehat y,t)\rangle&\ge a\|y-\widehat y\|^2,\\
 \|G(y,t)-G(\widehat y,t)\|&\le b\|y-\widehat y\|.
\end{align}
The operator is continuously differentiable in $(y,t)$ and satisfies $\|\partial_tG(y,t)\|\le b_t$. Its zero trajectory is bounded. Each loss is Lipschitz in $y$ on every compact set uniformly in time.
\end{assumption}
For fixed $t$, the mapping $y\mapsto y-\gamma G(y,t)$ is a contraction for $0<\gamma<2a/b^2$, since its squared Lipschitz constant is at most $1-2\gamma a+\gamma^2b^2$. Its unique fixed point is denoted by $y^\dagger(t)$. Strong monotonicity applied to profiles differing only in block $i$ implies strong convexity of the loss in its own action. Consequently,
\begin{equation}
 y_i^\dagger(t)=\arg\min_{w\in\mathbb R^r}\ell_i(w,y_{-i}^\dagger(t),t),\qquad
 G(y^\dagger(t),t)=0.
 \label{eq:NE}
\end{equation}
Thus $y^\dagger$ is the unique instantaneous Nash equilibrium. The Jacobian obeys $v^\top D_yGv\ge a\|v\|^2$, so the implicit function theorem yields
\begin{equation}
 \dot y^\dagger=-[D_yG(y^\dagger,t)]^{-1}\partial_tG(y^\dagger,t),
 \qquad \|\dot y^\dagger\|\le b_t/a.
 \label{eq:target_speed}
\end{equation}
Neither this equilibrium nor its velocity is assumed known to the controller.

\subsection{Plant and information structure}
Each plant admits the high-order representation
\begin{equation}
 y_i^{(n)}=d_i(Y_i,t)+A_i(Y_i,t)u_i,\qquad
 Y_i=\operatorname{col}(y_i,y_i^{(1)},\ldots,y_i^{(n-1)}),
 \label{eq:plant}
\end{equation}
with common order $n\ge1$, $d_i\in\mathbb R^r$, and $A_i\in\mathbb R^{r\times r}$. As in \cite{duan2021high}, actuation is full on the domain where $A_i$ is nonsingular. Assume the coefficient functions are sufficiently regular for local existence and continuation on this domain; additional smoothness is imposed in the barrier construction. Agent $i$ uses its measured $Y_i$, the current peer configurations $y_{-i}$, its own plant model and private loss, and its local controller states. Thus the architecture assumes full physical-action information obtained through direct sensing, not access to peer losses or internal decisions. No explicit inter-agent communication or exchange of decision variables is required.

On the nonsingular domain an auxiliary input $w_i$ is implemented via
\begin{equation}
 u_i=A_i(Y_i,t)^{-1}[w_i-d_i(Y_i,t)],
 \qquad y_i^{(n)}=w_i.
 \label{eq:inversion}
\end{equation}
Global nonsingularity with uniformly bounded inverse is the ideal actuation condition. Otherwise, the inversion must be maintained by the trajectory itself.

\subsection{Evaluation criteria}
For stationary losses the aim is $y(t)\to y^\dagger$. For moving losses define the accumulated absolute cost deviation
\begin{equation}
 \mathcal R(T)=\int_0^T\sum_{i=1}^N
 |\ell_i(y(t),t)-\ell_i(y^\dagger(t),t)|\,dt
 \label{eq:regret}
\end{equation}
and the equilibrium path length
\begin{equation}
 \mathcal P(T)=\int_0^T\|\dot y^\dagger(t)\|\,dt.
 \label{eq:path}
\end{equation}
We refer to $\mathcal R$ as realization regret. It compares the entire profile with the instantaneous Nash profile and is not unilateral-deviation regret. Both quantities are used for analysis, not feedback implementation.

\section{Polynomial realization law and small-gain analysis}\label{sec:design}
\subsection{Controller}
Let $s_i\in\mathbb R^r$ be the internal strategic decision of player $i$. Its evolution is governed by
\begin{equation}
 \dot s_i=-\kappa G_i(s_i,y_{-i},t),\qquad\kappa>0.
 \label{eq:decision}
\end{equation}
Each player evaluates its own gradient at its own intended action and the observed actions of all other players. The stacked operator is denoted by $\mathcal G(s,y,t)=\operatorname{col}_iG_i(s_i,y_{-i},t)$. In particular, $\mathcal G(s,s,t)=G(s,t)$.

Choose a monic Hurwitz polynomial
\begin{equation}
 \pi(\lambda)=\lambda^n+c_{n-1}\lambda^{n-1}+\cdots+c_1\lambda+c_0
 \label{eq:polynomial}
\end{equation}
and a mechanical bandwidth parameter $\omega>0$. The nominal virtual input is assigned directly as
\begin{equation}
 \boxed{w_i^0=-c_0\omega^n(y_i-s_i)
       -\sum_{j=1}^{n-1}c_j\omega^{n-j}y_i^{(j)}.}
 \label{eq:servo}
\end{equation}
The physical input is given by \eqref{eq:inversion}, with $w_i=w_i^0+p_i$, where $p_i$ is zero in the nominal protocol and represents a possible external correction otherwise. The same controller is used for static and moving games. Crucially, the implementation of \eqref{eq:servo} does not require $\dot s_i$, let alone its higher derivatives, nor does it generate intermediate command variables. Only $s_i$ is a dynamic controller state. The derivatives of $y_i$ in \eqref{eq:servo} are the available physical state components, as stipulated in Section~\ref{sec:problem}.

For an order-two system, choosing $\pi(\lambda)=(\lambda+1)^2$ gives the familiar critically damped virtual servo
\begin{equation}
 w_i^0=-\omega^2(y_i-s_i)-2\omega\dot y_i.
 \label{eq:PD}
\end{equation}
The novelty is not the polynomial assignment in isolation, but its interconnection with the measured-peer gradient flow and the performance guarantees for that interconnection.

\subsection{Two interacting error channels}
Let $y^{(j)}=\operatorname{col}_iy_i^{(j)}$ and define the strategic error and scaled mechanical error by
\begin{equation}
 e=s-y^\dagger(t),\qquad
 \xi=\operatorname{col}(y-s,\omega^{-1}y^{(1)},\ldots,
                  \omega^{-(n-1)}y^{(n-1)}).
 \label{eq:errors}
\end{equation}
Write $d=Nr$, $p=\operatorname{col}_ip_i$, and let $f_1,f_n$ be the first and last coordinate vectors in $\mathbb R^n$. Denote by $F_\pi$ the companion matrix with superdiagonal entries one and last row $(-c_0,\ldots,-c_{n-1})$. Then the exact mechanical dynamics are
\begin{equation}
 \dot\xi=\omega(F_\pi\otimes I_d)\xi
 -(f_1\otimes I_d)\dot s+\omega^{-(n-1)}(f_n\otimes I_d)p.
 \label{eq:mechanics}
\end{equation}
The strategic dynamics obey
\begin{equation}
 \dot e=-\kappa G(s,t)-\kappa[\mathcal G(s,y,t)-G(s,t)]-\dot y^\dagger(t).
 \label{eq:strategic}
\end{equation}
Equation~\eqref{eq:mechanics} identifies the strategic velocity as the input to the mechanical subsystem. Equation~\eqref{eq:strategic} identifies the physical discrepancy as an input to the game subsystem. Neither equation is interpreted as a cascade.

Let $B>0$ be any valid mixed-profile Lipschitz bound satisfying
\begin{equation}
 \|\mathcal G(s,y,t)-G(s,t)\|\le B\|y-s\|.
 \label{eq:mixed}
\end{equation}
One always may choose $B=\sqrt N b$ under Assumption~\ref{ass:game}, by bounding each block difference using the Lipschitz constant $b$ of $G$. A sharper $B$ may be available from the structure of the game; it affects the admissible rate in the small-gain condition below. Since $G(y^\dagger,t)=0$,
\begin{equation}
 \|\dot s\|\le\kappa(b\|e\|+B\|\xi\|).
 \label{eq:speed}
\end{equation}
Strong monotonicity similarly yields
\begin{equation}
 D^+\|e\|\le-\kappa a\|e\|+\kappa B\|\xi\|+\|\dot y^\dagger\|.
 \label{eq:strategicnorm}
\end{equation}

\subsection{A quantitative small-gain condition}
Let $P=P^\top\succ0$ solve
\begin{equation}
 F_\pi^\top P+PF_\pi=-I_n.
 \label{eq:P}
\end{equation}
Define $m=\lambda_{\min}(P)$, $M=\lambda_{\max}(P)$,
\[
 u=\|e\|,\quad v=\sqrt{\xi^\top(P\otimes I_d)\xi},\quad
 \alpha=\frac{\omega}{2M},\quad
 \beta=\sqrt{f_1^\top Pf_1},\quad
 \chi=\omega^{-(n-1)}\sqrt{f_n^\top Pf_n},\quad
 g=\frac{B}{\sqrt m}.
\]
In particular, $\|\xi\|\le v/\sqrt m$. Differentiation of the mechanical norm using \eqref{eq:mechanics} gives
\begin{equation}
 D^+v\le-\alpha v+\beta\|\dot s\|+\chi\|p\|.
 \label{eq:mechanicalnorm}
\end{equation}
This norm inequality follows from Cauchy--Schwarz in the $P\otimes I_d$ inner product; it also holds at the origin in the Dini sense.

Combining \eqref{eq:speed}, \eqref{eq:strategicnorm}, and \eqref{eq:mechanicalnorm} leads to the positive comparison system
\begin{equation}
 D^+z\le Cz+\upsilon,\qquad z=\begin{bmatrix}u\\v\end{bmatrix},\quad
 C=\begin{bmatrix}-\kappa a&\kappa g\\
 \beta\kappa b&-\alpha+\beta\kappa g
 \end{bmatrix},\quad
 \upsilon=\begin{bmatrix}\|\dot y^\dagger\|\\\chi\|p\|\end{bmatrix}.
 \label{eq:comparison}
\end{equation}
This matrix is Metzler. The mechanical channel retains a positive decay coefficient $\alpha-\beta\kappa g$ provided $\kappa$ is sufficiently small. Its round-trip gain with the strategic channel is
\[
 \mathfrak g=\frac{g}{a}\frac{\beta\kappa b}{\alpha-\beta\kappa g}.
\]
Thus $\mathfrak g<1$ with a positive denominator is equivalent to the following explicit rate condition:
\begin{equation}
 \boxed{0<\kappa<\frac{\alpha}{\beta g(1+b/a)}
 =\frac{\omega\sqrt m}{2M\beta B(1+b/a)}.}
 \label{eq:smallgain}
\end{equation}
Equivalently, fixing $\kappa$ permits the mechanical bandwidth to be selected above a finite threshold. The condition is sufficient and is not claimed to be necessary.

\begin{theorem}[Coupled realization stability]\label{thm:certificate}
Under Assumption~\ref{ass:game}, choose $\pi$, $\omega$ and $\kappa$ satisfying \eqref{eq:smallgain}. Then $C$ is Hurwitz and the interconnected dynamics satisfy
\begin{equation}
 z(t)\le e^{C(t-t_0)}z(t_0)+
 \int_{t_0}^t e^{C(t-\theta)}\upsilon(\theta)\,d\theta
 \label{eq:ISS}
\end{equation}
on every interval of validity of \eqref{eq:inversion}. Moreover, there is a positive weighted norm $W$ of $(e,\xi)$ and a constant $\nu>0$ such that
\begin{equation}
 D^+W\le-\nu W+\ell_1\|\dot y^\dagger\|+\ell_2\chi\|p\|,
 \quad
 W=\ell^\top z,\quad \ell=-C^{-\top}\mathbf 1 .
 \label{eq:W}
\end{equation}
The vector $\ell$ is strictly positive. If $y^\dagger$ and both inputs are bounded and the inversion is globally valid, the plant and controller states remain bounded.
\end{theorem}
\noindent\emph{Proof.}
Condition~\eqref{eq:smallgain} implies
$\alpha-\beta\kappa g>0$ and
\[
 \det C=\kappa a(\alpha-\beta\kappa g)-\beta\kappa^2bg>0.
\]
The trace is negative, so $C$ is Hurwitz. Since it is Metzler, its exponential is nonnegative, and the vector comparison principle establishes \eqref{eq:ISS}. Also $-C^{-1}=\int_0^\infty e^{Ct}\,dt\ge0$ with strictly positive diagonal entries; hence $\ell>0$ and $\ell^\top C=-\mathbf1^\top$. Multiplying \eqref{eq:comparison} by $\ell^\top$ implies \eqref{eq:W} for $\nu=1/\max_j\ell_j$. The weighted norm is equivalent to the Euclidean norm of $(e,\xi)$. The output and physical derivative reconstruction are
\begin{equation}
 y-y^\dagger=e+(f_1^\top\otimes I_d)\xi,\quad
 y^{(j)}=\omega^j(f_{j+1}^\top\otimes I_d)\xi,\quad 1\le j<n,
 \quad s=y^\dagger+e.
 \label{eq:reconstruct}
\end{equation}
Boundedness therefore follows from \eqref{eq:ISS}, the Hurwitz property, and the bounded equilibrium. \hfill$\square$

\begin{corollary}[Exponential stationary realization]\label{thm:stationary}
For a stationary game, with globally nonsingular actuation and uniformly bounded inverse, the nominal controller $p=0$ achieves exponential convergence:
\begin{equation}
 \|y(t)-y^\dagger\|
 \le k_W e^{-\nu t}W(0),\qquad
 k_W=\max\{1/\ell_1,\,1/(\sqrt m\,\ell_2)\}.
 \label{eq:stationary}
\end{equation}
\end{corollary}
\noindent\emph{Proof.}
With $\dot y^\dagger=0$ and $p=0$, \eqref{eq:W} implies $W(t)\le e^{-\nu t}W(0)$. The output relation \eqref{eq:reconstruct} yields $\|y-y^\dagger\|\le u+v/\sqrt m\le k_W W$. Global continuation follows from boundedness and global nonsingularity. \hfill$\square$

\section{Cumulative performance in moving games}\label{sec:budget}
A distinctive feature of \eqref{eq:servo} is that the reference velocity is handled as an interconnection signal, rather than generating an independent approximation error. Thus the moving-game analysis requires only the actual equilibrium path length and the cumulative input correction
\begin{equation}
 \mathcal S(T)=\int_0^T\|p(t)\|\,dt.
 \label{eq:correction}
\end{equation}
Define $h^\top=(1,\;1/\sqrt m)$ and $K=-C^{-1}$. By Theorem~\ref{thm:certificate}, $K$ is nonnegative. Let $f_1^{(2)},f_2^{(2)}$ denote the coordinate vectors of $\mathbb R^2$.

\begin{theorem}[Path-length and correction bound]\label{thm:budget}
Under the hypotheses of Theorem~\ref{thm:certificate}, on any interval $[0,T]$ of validity of the controller,
\begin{equation}
 \int_0^T\|y(t)-y^\dagger(t)\|\,dt
 \le C_0+C_P\mathcal P(T)+C_S\mathcal S(T)
 \label{eq:integral}
\end{equation}
with explicit coefficients
\[
 C_0=h^\top Kz(0),\quad C_P=h^\top K f_1^{(2)},\quad
 C_S=\chi h^\top Kf_2^{(2)}.
\]
If the controller is well defined globally and $p$ is uniformly bounded, then
\begin{equation}
 \boxed{\mathcal R(T)\le L_\ell C_0+
 L_\ell C_P\mathcal P(T)+L_\ell C_S\mathcal S(T)}
 \label{eq:regret_bound}
\end{equation}
for a constant $L_\ell$ independent of $T$. In particular,
$\mathcal P(T)=o(T)$ and $\mathcal S(T)=o(T)$ imply
$\lim_{T\to\infty}\mathcal R(T)/T=0$.
\end{theorem}
\noindent\emph{Proof.}
Integrate \eqref{eq:ISS} with $t_0=0$ and use nonnegativity of the exponential and inputs. Interchanging integrations in the convolution and bounding the integration interval by $[0,\infty)$ gives
\[
 \int_0^T z(t)\,dt
 \le K\left(z(0)+
 \begin{bmatrix}\mathcal P(T)\\\chi\mathcal S(T)\end{bmatrix}\right).
\]
Since $\|y-y^\dagger\|\le h^\top z$, this proves \eqref{eq:integral}. Assumption~\ref{ass:game} bounds the equilibrium and its derivative, and the bounded correction makes $\upsilon$ bounded. Theorem~\ref{thm:certificate} implies bounded $y$ and $y^\dagger$. Uniform Lipschitz continuity on a compact ball containing these profiles supplies a finite constant $L_\ell$ such that
\[
 \sum_i|\ell_i(y,t)-\ell_i(y^\dagger,t)|\le L_\ell\|y-y^\dagger\|.
\]
Integration gives \eqref{eq:regret_bound}, and division by $T$ proves the limit statement. \hfill$\square$

\begin{corollary}[Nominal moving-game realization]\label{thm:dynamic}
For globally nonsingular actuation and uniformly bounded inverse, the nominal controller achieves
$\mathcal R(T)\le L_\ell(C_0+C_P\mathcal P(T))$.
In particular, sublinear equilibrium path length implies vanishing average realization regret.
If additionally $\dot y^\dagger(t)\to0$, then $\|y(t)-y^\dagger(t)\|\to0$.
\end{corollary}
\noindent\emph{Proof.}
Set $p=0$ in \eqref{eq:regret_bound}. If $\dot y^\dagger(t)\to0$, the convolution of this bounded vanishing input with the exponentially decaying comparison kernel in \eqref{eq:ISS} tends to zero, as does its homogeneous term. \hfill$\square$

For example, the bound in \eqref{eq:target_speed} can be sharpened pointwise to $\|\dot y^\dagger(t)\|\le a^{-1}\|\partial_tG(y^\dagger(t),t)\|$. Hence $\partial_tG(y^\dagger(t),t)\to0$ is a sufficient condition for both sublinear path length and asymptotic tracking. The average-regret guarantee itself only needs the integral path-length condition. In contrast to approaches involving command-filter discrepancies, there is no artificial term of the form $\epsilon T$ in \eqref{eq:regret_bound}. This does not imply exact instantaneous tracking of a persistently moving equilibrium: its nonvanishing motion can still produce a linear path length and nonzero average regret.

\section{Actuation feasibility}\label{sec:safety}
The small-gain estimate is valid in the nonsingular domain of the physical input map. It does not by itself imply that the plant stays in that domain. We therefore distinguish a nominal region certificate from an optional standard safety projection.

\subsection{Invariant nonsingular sublevels}
For a stationary game write $X=\operatorname{col}(e,\xi)$ and use \eqref{eq:reconstruct} to express the physical states $Y_i(X)$. Define
\[
 \Sigma(t)=\{X:\det A_i(Y_i(X),t)=0\text{ for some }i\},\qquad
 W_{\rm crit}=\inf_{t\ge0,\,X\in\Sigma(t)}W(X),
\]
with the infimum of an empty set equal to $+\infty$.
\begin{theorem}[Passive feasibility]\label{thm:regional}
Suppose the stationary nominal controller satisfies \eqref{eq:smallgain} and the singular set is uniformly separated from $X=0$, i.e.,
$\inf_{t\ge0,\,X\in\Sigma(t)}\|X\|>0$. Then $W_{\rm crit}>0$. Every initialization with $W(X(0))<W_{\rm crit}$ remains nonsingular for all time and satisfies \eqref{eq:stationary}. In particular, every sublevel $\{X:W(X)\le c\}$ with $0<c<W_{\rm crit}$ is positively invariant and excludes the singular set.
\end{theorem}
\noindent\emph{Proof.}
The equivalence of $W$ to the Euclidean norm gives $W_{\rm crit}>0$. On any interval of nonsingular operation, $W(t)\le e^{-\nu t}W(0)<W_{\rm crit}$ holds by \eqref{eq:W}. This strictly excludes a first encounter with the singular set. Bounded reconstruction and continuity of the actuation map give continuation on any finite time interval. The state therefore remains nonsingular for all time, and \eqref{eq:stationary} applies. \hfill$\square$

\subsection{Safety projection as an external correction}
When operation outside the certified nominal sublevel is needed, let smooth functions $b_{ik}(Y_i,t)\ge0$ define an admissible region on which $A_i$ remains nonsingular. For example, a determinant margin $b_{i1}=\det(A_i)^2-\varepsilon$, $\varepsilon>0$, can be used on a suitable operating domain. Alternatively, one may choose geometric constraints lying strictly within a nonsingular kinematic branch. The only requirement for the subsequent interconnection analysis is that the input modification $p$ be generated by a well-defined safety mechanism.

We employ the standard high-order control barrier construction \cite{xiao2021high} rather than develop a new barrier design. In the virtual integrator chain $\dot Y_i=f_c(Y_i)+g_c w_i$, each smooth barrier of relative degree $m_{ik}$ generates a recursive admissible set and a final affine input constraint. With $\mathscr L_f=\partial_t+D_Y(\cdot)f_c$, $\mathscr L_g=D_Y(\cdot)g_c$, and positive constants $\gamma_{ik,j}$, define
\[
 \beta_{ik,0}=b_{ik},\qquad
 \beta_{ik,j}=(\mathscr L_f+\gamma_{ik,j})\beta_{ik,j-1},
 \quad 1\le j<m_{ik}.
\]
The admissible set requires all $\beta_{ik,j}\ge0$. The final constraint is
\[
 (\mathscr L_g\beta_{ik,m_{ik}-1})w_i
 \ge-(\mathscr L_f+\gamma_{ik,m_{ik}})\beta_{ik,m_{ik}-1}.
\]
Denote the intersection of these halfspaces by $\mathcal H_i(Y_i,t)$. The implemented auxiliary input is the Euclidean projection
\begin{equation}
 w_i=\arg\min_{w\in\mathcal H_i(Y_i,t)}\tfrac12\|w-w_i^0\|^2,\qquad
 p_i=w_i-w_i^0 .
 \label{eq:projection}
\end{equation}
For a single nondegenerate halfspace this is a closed-form normal correction; for multiple constraints it is a convex quadratic program. No specific projection structure is required by the small-gain proof.

\begin{assumption}[Feasible safety intervention]\label{ass:safety}
The selected barriers have constant relative degree and sufficient regularity on the operating domain. Initial states satisfy all recursive admissibility conditions. The projection is feasible and defines a locally well-posed feedback there, with bounded correction $p$ along admissible trajectories. The admissible region excludes actuation singularities; on every finite time interval, bounded admissible states are separated from the singular set. No unmodeled actuator saturation is imposed.
\end{assumption}
These are explicit feasibility and boundedness hypotheses, not automatic consequences of selecting a determinant barrier. They can be checked for individual plant models; Section~\ref{sec.5} provides an explicit geometric example.

\begin{corollary}[Constrained realization]\label{thm:safe}
Under Assumptions~\ref{ass:game} and~\ref{ass:safety}, and condition~\eqref{eq:smallgain}, the safety-projected controller remains admissible and well defined for all time, with bounded errors. In a stationary game,
\begin{equation}
 \limsup_{t\to\infty}\|y(t)-y^\dagger\|
 \le C_S\limsup_{t\to\infty}\|p(t)\|.
 \label{eq:asymptotic}
\end{equation}
Thus a vanishing correction recovers exact realization. In a moving game the regret obeys \eqref{eq:regret_bound}. In particular, simultaneous sublinear growth of $\mathcal P(T)$ and $\mathcal S(T)$ gives vanishing average regret even with intermittent safety interventions.
\end{corollary}
\noindent\emph{Proof.}
The high-order barrier comparison argument gives forward invariance of the recursive admissible set: the final inequality yields $\dot\beta_{ik,m_{ik}-1}\ge-\gamma_{ik,m_{ik}}\beta_{ik,m_{ik}-1}$, and recursion establishes nonnegativity of all preceding barriers. The bounded correction and Theorem~\ref{thm:certificate} ensure bounded reconstruction, so Assumption~\ref{ass:safety} gives global continuation. In the stationary case, $\upsilon=\chi f_2^{(2)}\|p\|$. Taking componentwise upper limits in the positive convolution \eqref{eq:ISS} yields $\limsup z\le\chi Kf_2^{(2)}\limsup\|p\|$. Multiplication by $h^\top$ proves \eqref{eq:asymptotic}. The moving-game conclusion is Theorem~\ref{thm:budget}. \hfill$\square$

The analysis therefore treats a safety mechanism as a modular correction to the virtual input. More elaborate barrier or constraint-handling algorithms can be substituted without modifying the strategic--mechanical small-gain argument, provided that their feasibility and boundedness properties are verified.

\section{Numerical study on planar manipulator networks}\label{sec.5}
We consider the same class of three-link planar robots as in \cite{elawady2020adaptive,li2017distributed,zhang2023collaboration}, with $N=10$. All trajectories reported below are newly computed using \eqref{eq:PD} and \eqref{eq:decision}. We simulate the exact task-space dynamics obtained after ideal model-based inversion, and reconstruct the nonsingularity indicator from the inverse kinematic branch. These tests examine the proposed strategic--mechanical interconnection under ideal actuation; they do not constitute joint-space torque simulations with model mismatch or hardware validation.

\subsection{Mechanical model and instantaneous objectives}
Let $q_i=(q_{i1},q_{i2},q_{i3})^\top$ denote the joint angles, and let $y_i=(p_{xi},p_{yi},\phi_i)^\top$ collect the end-effector location and orientation. All links have length $0.5\,\mathrm m$ and mass $1\,\mathrm{kg}$. With the task-space Jacobian $J_i^{\rm kin}$, the inertia matrix $M_i\succ0$, Coriolis/centrifugal matrix $C_i$ and gravity vector $g_i^{\rm grav}$, the equations are
\begin{align}
 \dot y_i&=J_i^{\rm kin}(q_i)\dot q_i,\\
 M_i(q_i)\ddot q_i+C_i(q_i,\dot q_i)\dot q_i+g_i^{\rm grav}(q_i)&=u_i.
\end{align}
Differentiation of the kinematics gives the order-two representation
\begin{equation}
 \ddot y_i=d_i(Y_i)+A_i(q_i)u_i,\qquad
 A_i(q_i)=J_i^{\rm kin}(q_i)M_i(q_i)^{-1}.
 \label{eq:3R}
\end{equation}
Here the joint configuration and velocity are available locally; a nonsingular kinematic branch is used when expressing the quantities in task coordinates. The determinant identity
$\det J_i^{\rm kin}=l_1l_2\sin q_{i2}$ identifies the loss-of-rank configurations $q_{i2}=k\pi$, $k\in\mathbb Z$.

Each robot trades off a preferred pose $d_i^{\rm pref}$ against the coordination penalty
\[
 \ell_i(y,t)=\tfrac12(y_i-d_i^{\rm pref}(t))^\top Q(y_i-d_i^{\rm pref}(t))
 +\tfrac{\gamma}{2}\sum_{j=1}^N(y_i-y_j)^\top R(y_i-y_j),
\]
where $Q=\operatorname{diag}(1,1,0.8)$, $R=I_3$, and $\gamma=0.35$.
The pseudo-gradient is
\[
 G_i(y,t)=Q(y_i-d_i^{\rm pref}(t))+\gamma\sum_{j=1}^N R(y_i-y_j).
\]
Writing $L_N=NI_N-\mathbf1\mathbf1^\top$, its Jacobian is $I_N\otimes Q+\gamma L_N\otimes R\succ0$. The unique benchmark is therefore
\[
 y^\dagger(t)=(I_N\otimes Q+\gamma L_N\otimes R)^{-1}
 (I_N\otimes Q)d^{\rm pref}(t),
 \qquad d^{\rm pref}=\operatorname{col}_i d_i^{\rm pref}.
\]
This benchmark is used only for evaluation.

\subsection{Controller parameters and geometric operating box}
For this quadratic game the monotonicity and Lipschitz constants are $a=0.8$ and $b=4.5$. The mixed-profile discrepancy is exactly
\[
 \mathcal G_i(s,y,t)-G_i(s,t)=\gamma\sum_{j\ne i}(s_j-y_j).
\]
Thus one can use the sharper constant $B=\gamma(N-1)=3.15$ in \eqref{eq:mixed}. We take $\pi(\lambda)=(\lambda+1)^2$, $\omega=20$, and $\kappa=0.08$. The solution to \eqref{eq:P} is
\[
 P=\begin{bmatrix}1.5&0.5\\0.5&0.5\end{bmatrix},
\]
giving the small-gain upper threshold $\kappa_{\max}=0.12404$. The two comparison eigenvalues are approximately $-0.02499$ and $-5.32659$, so the implemented parameters satisfy \eqref{eq:smallgain}.

Rather than evaluate a model-dependent determinant barrier, we select a task-space box
\[
 \underline y=(0.70,-0.12,-0.12)^\top,\qquad
 \overline y=(1.20,0.12,0.12)^\top .
\]
For task coordinates $(p_x,p_y,\phi)$, the wrist position is
$(p_x-\tfrac12\cos\phi,p_y-\tfrac12\sin\phi)$. In the entire box its radius is bounded below by $0.20$ and above by
$\sqrt{(1.20-0.5\cos(0.12))^2+(0.12+0.5\sin(0.12))^2}<0.73$.
Since $l_1=l_2=0.5$, both wrist singularities (radius zero or one) are excluded. On a fixed inverse-kinematic branch the Jacobian is nonsingular, as is $A_i$.

The lower and upper faces of this box have relative degree two. Applying the standard barrier projection \eqref{eq:projection} with both barrier gains equal to $\rho=3$ yields componentwise bounds
\[
 -2\rho\dot y_i-\rho^2(y_i-\underline y)
 \le w_i\le
 -2\rho\dot y_i+\rho^2(\overline y-y_i).
\]
The interval width $\rho^2(\overline y-\underline y)$ is strictly positive. Hence $w_i$ is simply the componentwise clipping of $w_i^0$ into these bounds. The first recursive conditions bound each velocity component on the box; these conditions hold at the chosen initialization. Moreover, the mixed-profile quadratic decision dynamics are a stable linear system in each $s_i$ driven by the bounded peer configurations and preferences. Thus $s_i$, $w_i^0$, and their projection corrections remain bounded under this safety mechanism. The box construction explicitly supplies the feasibility conditions required by Assumption~\ref{ass:safety} on the selected branch.

Let $\varphi_i=2\pi(i-1)/N$. We initialize
\[
 y_i(0)=(0.81+0.035\sin\varphi_i,\,
         0.018\cos\varphi_i,\,0.015\sin\varphi_i)^\top,\qquad
 \dot y_i(0)=0,\quad s_i(0)=y_i(0).
\]
The preferred pose is defined as
\[
 d_i^{\rm pref}(t)=(d_x+0.025\cos\varphi_i+A\sin\theta(t),\,
 0.025\sin\varphi_i,\,0.03\cos\varphi_i)^\top.
\]
The five cases use the settings in Table~\ref{tab:settings}. The horizon is $T=200$; numerical integration uses DOP853 with relative tolerance $10^{-8}$, absolute tolerance $10^{-10}$, and maximum step $0.1$. The path length, regret, and cumulative correction are integrated together with the state. All reported quantities are computed from the revised controller; no numerical data from the command-filtered controller are reused.

\begin{table}[H]
\centering
\caption{Settings for the five task-space simulations.}
\label{tab:settings}
\begin{tabular}{lcccc}
\toprule
Case & $d_x$ & $A$ & $\theta(t)$ & Projection\\
\midrule
Stationary nominal & 0.99 & 0 & 0 & No\\
Stationary projected & 1.32 & 0 & 0 & Yes\\
Slowing feasible & 1.00 & 0.09 & $0.4(\sqrt{1+t}-1)$ & Yes\\
Periodic feasible & 1.00 & 0.09 & $0.2t$ & Yes\\
Slowing constrained & 1.12 & 0.17 & $0.4(\sqrt{1+t}-1)$ & Yes\\
\bottomrule
\end{tabular}
\end{table}

\subsection{Stationary realization and safety intervention}
\begin{figure}[H]
 \centering
 \includegraphics[width=\textwidth]{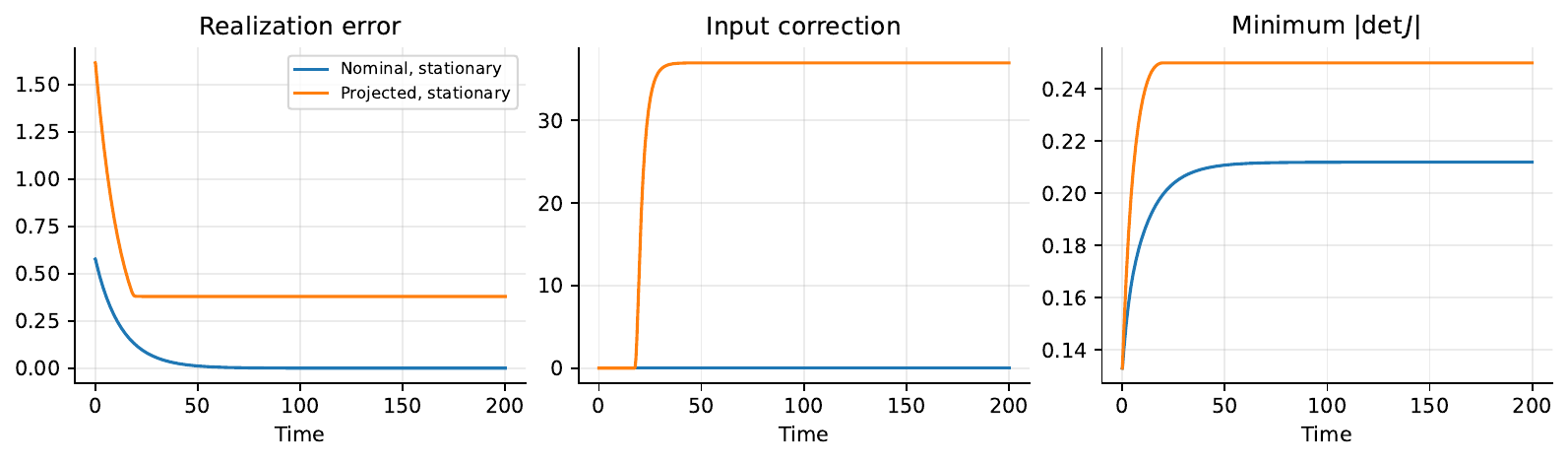}
 \caption{Stationary nominal realization and safety-projected realization with an infeasible unconstrained target. The third panel reports the minimum absolute task-space Jacobian determinant across agents.}
 \label{fig:stationary}
\end{figure}

In the first case the stationary Nash equilibrium lies in the interior of the operating box. The nominal law drives the realization error to $9.59\times10^{-8}$ at the terminal time and the minimum absolute kinematic determinant over the sampled trajectory remains $0.1330$. In the second case the unconstrained Nash equilibrium lies beyond the imposed upper position bound. Consequently the projected controller maintains the box, but the final realization error remains $0.3797$ and the mean accumulated correction is $33.01$ over the integration horizon. This is consistent with the fact that exact realization of an equilibrium incompatible with the prescribed safe box cannot be expected. Figure~\ref{fig:stationary} shows the respective transients and kinematic singularity indicator.

\subsection{Moving equilibrium and cumulative performance}
\begin{figure}[H]
 \centering
 \includegraphics[width=\textwidth]{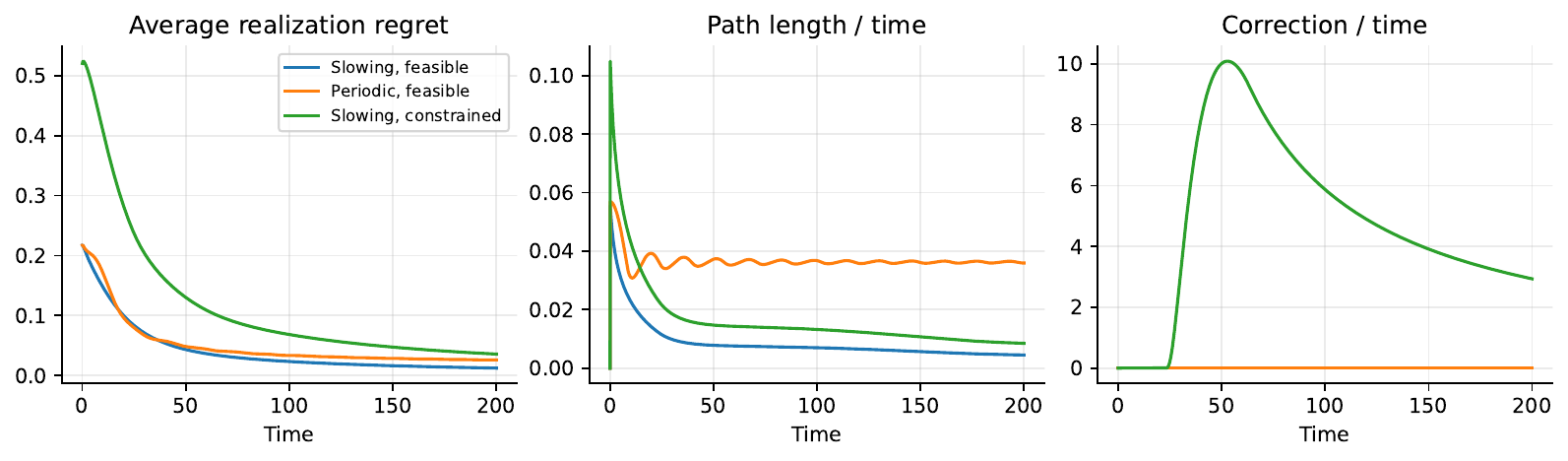}
 \caption{Moving-game performance: average realization regret and normalized equilibrium path length and intervention budget.}
 \label{fig:moving}
\end{figure}

The slowing phase has instantaneous frequency $0.2/\sqrt{1+t}$, so the corresponding equilibrium path length is $\mathcal O(\sqrt T)$ for bounded sinusoidal preferences. The periodic phase has constant frequency and the resulting nonconstant periodic equilibrium has path length $\mathcal O(T)$. Figure~\ref{fig:moving} compares average realization regret and the two cumulative input budgets. The nominally feasible slowing and periodic cases have zero correction over the simulated interval. The slowing case has smaller mean regret ($0.01226$) than the periodic case ($0.02589$) at $T=200$. For the slowing constrained case, the moving equilibrium can exceed the box limit; the safety correction becomes nonzero and the mean regret is higher ($0.03563$). These observations are consistent with the distinct terms of the bound in \eqref{eq:regret_bound}. They illustrate finite-horizon behavior rather than establishing an asymptotic limit independently of the analysis.

\begin{table}[H]
\centering
\caption{Evaluation of the revised controller at $T=200$. The determinant column is the smallest sampled $|\det J_i^{\rm kin}|$ over all agents and times.}
\label{tab:results}
\small\setlength{\tabcolsep}{4pt}
\begin{tabular}{lccccc}
\toprule
Case & $\|y(T)-y^\dagger(T)\|$ & $\mathcal R(T)/T$ & $\mathcal P(T)/T$ & $\mathcal S(T)/T$ & Min.\ determinant\\
\midrule
Stationary nominal & $9.59\,10^{-8}$ & 0.00565 & 0 & 0 & 0.1330\\
Stationary projected & 0.37968 & 0.10562 & 0 & 33.0074 & 0.1330\\
Slowing feasible & 0.01888 & 0.01226 & 0.00449 & 0 & 0.1330\\
Periodic feasible & 0.12073 & 0.02589 & 0.03594 & 0 & 0.1330\\
Slowing constrained & 0.03566 & 0.03563 & 0.00847 & 2.93486 & 0.1330\\
\bottomrule
\end{tabular}
\end{table}
All projected trajectories satisfy the box constraints at the sampled times to numerical tolerance. The results confirm that the mixed-profile decision law can be realized using a direct high-order servo without introducing filter states. A comparison with the related command-filtered method under matched bandwidth and physical input constraints is left to future work.

\section{Conclusion}\label{sec.6}
We have presented a feedback-coupled Nash realization protocol based on a mixed-profile gradient flow and a directly assigned Hurwitz polynomial. Instead of tracking successive reference derivatives, the mechanical subsystem treats the strategic velocity as an interconnection input. An explicit small-gain condition yields exponential stationary realization and quantifies the effect of both equilibrium variation and virtual input correction. The cumulative performance estimate has no reference-filter residual term. Nonsingular operation is addressed by a positive-comparison-based invariant region and a standard safety projection, whose correction enters the same performance estimate. Task-space manipulator simulations demonstrate these operating regimes. Future work will address partial-action information, uncertain inversion, actuator limits and comparisons at matched control effort.

\bibliographystyle{agsm}
\bibliography{apssamp}
\end{document}